\documentclass[electronics,article,submit,moreauthors]{Definitions/mdpi}
\AtBeginDocument{\nolinenumbers}
\usepackage{algorithm}
\usepackage{algorithmic}
\usepackage{placeins}
\usetikzlibrary{arrows.meta,positioning,fit,backgrounds}
\graphicspath{{figures/}}
\newcommand{\task}{\mathcal{T}}
\newcommand{\score}{s}
\newcommand{\gate}{\tau}
\newcommand{\loss}{\mathcal{L}}
\firstpage{1}
\pubvolume{1}
\issuenum{1}
\articlenumber{0}
\pubyear{2026}
\copyrightyear{2026}
\datereceived{ }
\daterevised{ }
\dateaccepted{ }
\datepublished{ }
\hreflink{https://doi.org/}
\Title{In-Network Task-Aware Tile Admission for Satellite Image Delivery}
\TitleCitation{In-Network Task-Aware Tile Admission for Satellite Image Delivery}
\Author{Guangcheng Qin $^{1}$, Zhiyuan Ren $^{2,*}$,Yuehan Li $^{2}$ and Wenchi Cheng $^{2}$}
\AuthorNames{Qin G., Zhiyuan Ren, Yuehan Li and Wenchi Cheng}
\AuthorCitation{Qin, G.; Ren, Z.; Li, Y.; Cheng, W.}
\address{%
$^{1}$ \quad National Key Laboratory of Multi-domain Data Collaborative Processing and Control, Yard No. 13, Dacheng Road, Fengtai District, Beijing, China.\\
$^{2}$ \quad School of Telecommunications Engineering, Xidian University, Xi'an 710071, China.}
\corres{Correspondence: zyren@xidian.edu.cn (Z.R.).}
\abstract{Satellite image delivery must preserve task-relevant evidence under varying downlink capacity. We present task-aware tile admission at an intermediate relay, with fixed-threshold and capacity-adaptive variants. A compact binary neural network scores each arriving tile using only its pixels, and a cached threshold filters packets before the egress FIFO. Full-image patch selectors trained against receiver task loss supervise the tile-local scorer offline. Fixed admission uses a validation-selected threshold; adaptive admission updates a monotonic capacity-conditioned curve through a separate periodic controller. In a native single-bottleneck component simulation over 743 visible-light fire/non-fire images, fixed and adaptive admission achieve 89.53\% and 91.57\% classification accuracy, respectively, compared with 77.90\% for ordinary forwarding. Fire recall rises from 52.64\% to 78.58\% and 83.58\%, respectively. Adaptive admission restores complete tile delivery at 2.5~Mbps and reaches 90.00\% accuracy on an intermediate-capacity trace. Score-aware queue protection attains higher accuracy, 94.32\%, while adaptive admission reduces sampled excess queue pressure by 74.11\%. A separate 4~s-dwell experiment measures mean per-trajectory p95 queue waits of 716.6~ms and 855.0~ms for adaptive admission and queue protection, respectively. Native tile scoring averages 11.53 microseconds. The two admission variants provide distinct task-quality and queue-load tradeoffs: adaptation improves accuracy over fixed admission in the tested multi-second dwell configurations, whereas fixed admission performs better under the tested rapid fluctuations.}
\begin{document}
\section{Introduction}
Satellite image return connects remote sensing observations to time-sensitive decisions on the ground. Forest-fire monitoring, for example, relies on transferring visual evidence across satellite downlinks whose available transmission resources change continuously over time. Field measurements of operational low-Earth orbit (LEO) constellations document pronounced throughput and latency variations caused by satellite orbital motion, beam switching, and weather attenuation~\cite{mohan2024starlink,ullah2025weather}. Consequently, semantic Earth-observation downlinks optimize communication resources around the specific information required by downstream inference tasks rather than transmitting raw pixels indiscriminately~\cite{hassan2024eo}.

\begin{figure}[!htbp]
\centering\includegraphics[width=0.94\linewidth,height=0.29\textheight,keepaspectratio]{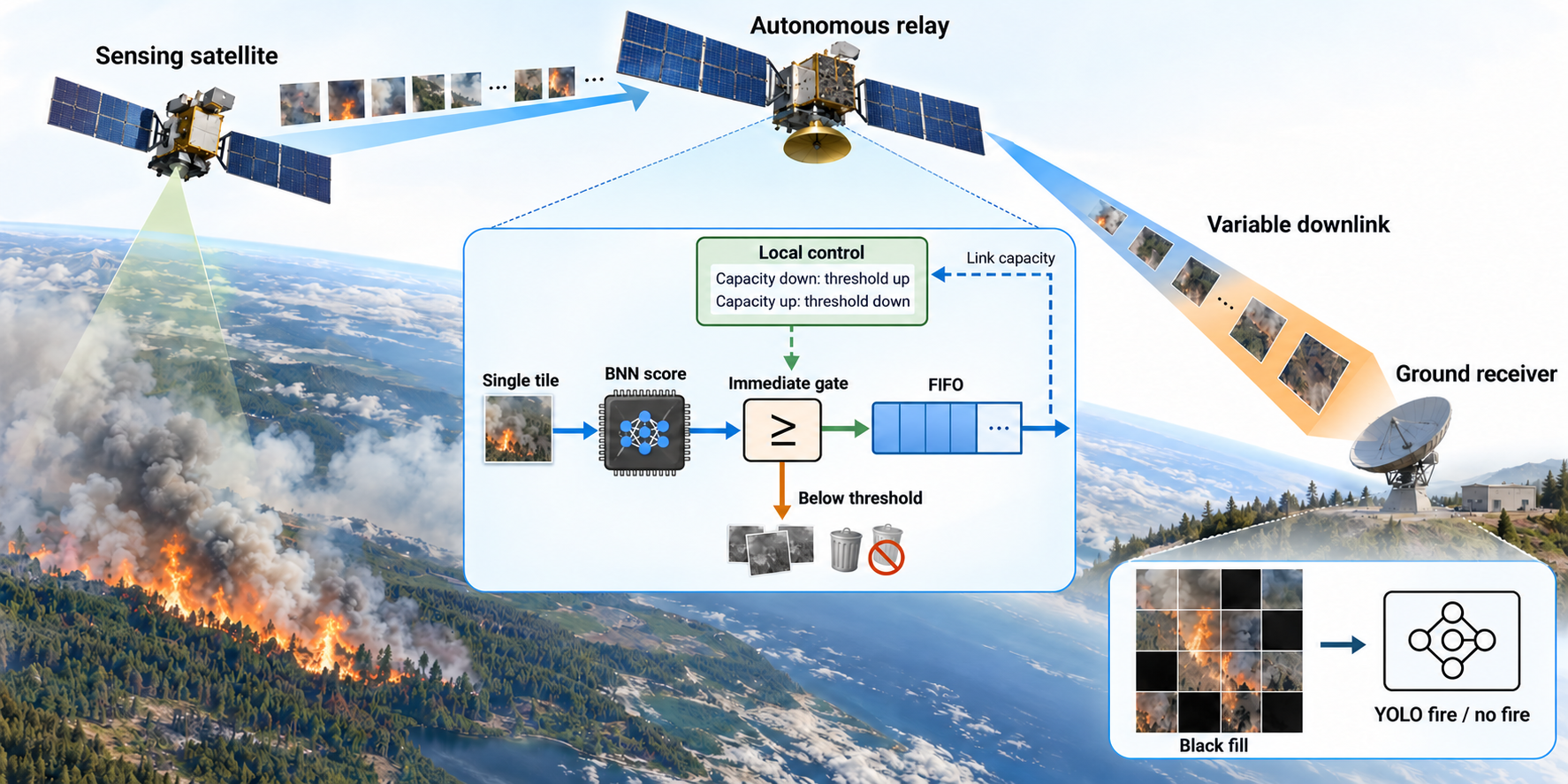}
\caption{Satellite forest-fire monitoring scenario. The sensing satellite emits spatial tiles. The autonomous relay computes a BNN score for one tile and immediately applies its cached threshold before FIFO admission. Local control raises or lowers the threshold with the egress service budget. The receiver fills missing tiles with black and evaluates the reconstructed image with YOLO.}
\label{fig:scenario}
\end{figure}

Different spatial regions within an image contribute unequally to machine analytics. Prior edge-visual systems leverage this asymmetry across various network stages: AWStream adapts video streaming using application accuracy--bandwidth profiles~\cite{zhang2018awstream}; Reducto filters camera frames using low-cost spatial features~\cite{li2020reducto}; AccMPEG allocates video encoding quality according to downstream analytics~\cite{du2022accmpeg}; and RegionFilter prunes spatial redundancy at resource-constrained edge nodes~\cite{chen2024regionfilter}. In the satellite relay scenario shown in Figure~\ref{fig:scenario}, the intermediate node directly observes the instantaneous service budget of the outgoing link. This localized observation creates a prime opportunity to selectively preserve task-critical image evidence as downlink capacity fluctuates.

In-network packet filtering provides a promising mechanism for this setting. Packet Wash introduces selective deletion of structured data chunks while packets are in flight~\cite{li2019packetwash,tuker2024trimming}. DINA extends this concept to packet-level semantic processing and coordinate-based image reconstruction~\cite{dina2026}. Building upon this execution model, we investigate autonomous task-aware tile admission. An intermediate relay node executes a compact binary neural network (BNN) directly on arriving packets to compute a retention score from the raw tile pixels. The node compares this score against a cached local threshold and immediately discards low-score packets before they can enter the egress transmission queue.

A fundamental design challenge is connecting localized, packet-level decisions to the global objective of the ground receiver. At the scoring instant, the intermediate node observes only a single $16\times16$ tile, whereas the receiver's inference performance depends on the collective set of tiles delivered before a strict task deadline. We bridge this mismatch through a coordinated two-stage learning pipeline. First, offline global patch selectors observe full images to identify salient regions; their preferences supervise the tile-local BNN student via knowledge distillation, mapping local pixel patterns onto a common training-distribution percentile scale for the task. Second, complete receiver-task feedback trains a capacity-conditioned admission curve that maps observed egress service rates to learned admission thresholds.

To reconcile microsecond packet-processing requirements with adaptive resource control, our system operates across two decoupled timescales:
\begin{enumerate}
\item \emph{Packet-level data path (microseconds)}: Each arriving packet undergoes immediate binary scoring and scalar threshold comparison.
\item \emph{Node-local control path (hundreds of milliseconds)}: A lightweight background process periodically monitors egress link capacity and publishes an updated threshold every 200\,ms.
\end{enumerate}
We develop and compare two realizations of this mechanism: \emph{fixed-threshold admission}, which enforces a constant validation-tuned threshold for minimal operational complexity, and \emph{capacity-adaptive admission}, which dynamically lowers the threshold as link capacity recovers.

In a native single-bottleneck evaluation using 743 visible-light fire/non-fire images, fixed and adaptive admission achieve 89.53\% and 91.57\% classification accuracy, respectively, compared with 77.90\% for ordinary score-blind forwarding. Adaptive admission restores complete tile delivery and 97.44\% accuracy when bandwidth returns to 2.5\,Mbps. We systematically examine the tradeoff between task quality and queue delay, evaluate sensitivity to control intervals and link dwell times, and profile hardware execution costs.

The paper makes three main contributions:
\begin{itemize}
\item A task-aware tile admission mechanism that combines BNN packet-local scoring, empirical cumulative score normalization, and immediate pre-queue filtering, with fixed-threshold admission serving as its foundational realization.
\item A capacity-adaptive policy that learns a monotonic threshold curve from end-to-end receiver feedback and queuing pressure, strictly isolating periodic resource adaptation from per-packet data forwarding.
\item A native SIMD-accelerated implementation and empirical evaluation comparing both variants against ordinary forwarding and reactive score-aware queue protection across diverse bandwidth dynamics and control timescales.
\end{itemize}

\section{Related Work}
Table~\ref{tab:related-position} compares representative systems by their decision location, required input, and processing mechanism.

\begin{table}[!htbp]
\centering\footnotesize
\caption{Positioning of representative systems and the proposed tile admission mechanism.}
\label{tab:related-position}
\setlength{\tabcolsep}{3pt}
\renewcommand{\arraystretch}{1.12}
\begin{tabularx}{\linewidth}{@{}>{\raggedright\arraybackslash}p{0.17\linewidth} >{\raggedright\arraybackslash}p{0.18\linewidth} >{\raggedright\arraybackslash}p{0.25\linewidth} >{\raggedright\arraybackslash}X@{}}
\toprule
Work & Decision location & Decision input & Main mechanism \\
\midrule
AWStream~\cite{zhang2018awstream} & Source & Accuracy--bandwidth profiles; available bandwidth & Adapts streaming parameters to preserve application accuracy. \\
\addlinespace
Packet Wash~\cite{li2019packetwash} & Forwarding node & Chunk significance metadata; network conditions & Removes selected chunks within a structured packet. \\
\addlinespace
OpenQueue~\cite{kogan2017openqueue} & Buffer manager & Packet attributes and values; buffer state & Programs admission, processing, and scheduling, including value-based pushout. \\
\addlinespace
AIFO~\cite{yu2021aifo} & Before a single FIFO & Packet rank; recent rank history; queue occupancy & Uses relative rank to admit or drop each arriving packet. \\
\addlinespace
N3IC~\cite{siracusano2022n3ic} & SmartNIC data plane & Extracted traffic features & Executes BNNs for traffic classification and anomaly detection. \\
\addlinespace
DINA~\cite{dina2026} & Intermediate node before egress & Packet payload and representation type; local egress state & Selects compatible packet transformations and preserves reconstruction metadata. \\
\addlinespace
This work & Intermediate relay before FIFO & Single-tile pixels; cached threshold & Computes a task-trained BNN score and immediately gates the packet; a separate controller maintains a fixed or capacity-adaptive threshold. \\
\bottomrule
\end{tabularx}
\end{table}

\subsection{Satellite resources and task-aware communication}
Recent measurement studies provide concrete empirical foundations for modeling dynamic satellite connectivity. Mohan et al. characterize Starlink access across global vantage points, capturing periodic throughput shifts driven by orbital reconfigurations~\cite{mohan2024starlink}. Ullah et al. quantify weather-induced link degradation~\cite{ullah2025weather}, while Wang et al. analyze large-scale Starlink addressing, routing paths, and latency properties~\cite{wang2026ipv6}. These observations underscore the necessity of resource-adaptive processing along satellite paths. For service-level modeling, Wang et al. analyze statistical delay and decoding-error constraints in 6G space--air--ground integrated networks (SAGINs) through an $\epsilon$-effective-capacity framework under finite-blocklength coding~\cite{wang2025multiqos}. In parallel, Hassan et al. optimize semantic Earth-observation downlinks through joint channel coding and resource scheduling~\cite{hassan2024eo}. Rather than re-encoding raw imagery, our intermediate node regulates packet admission using its local egress service budget.

Task-aware communication aligns network resource allocation with downstream analytics performance. AWStream profiles application accuracy against bandwidth to tune source frame rates and resolutions~\cite{zhang2018awstream}. Reducto filters camera frames early using lightweight visual difference features~\cite{li2020reducto}. AccMPEG estimates macroblock contributions to downstream inference to guide video compression~\cite{du2022accmpeg}. RegionFilter detects and suppresses spatial redundancy within frames on edge nodes~\cite{chen2024regionfilter}. Complementing these systems, deep joint source-channel coding (DeepJSCC) learns end-to-end semantic representations for wireless transmission~\cite{bourtsoulatze2019jscc}, and DeepSC develops transformer-based semantic communication frameworks~\cite{xie2021deepsc}.

Deploying semantic transmission over standardized wireless systems also requires connecting learned features to practical transmission formats. Fu et al. propose a digital--analog framework for this purpose, addressing the transport of task-relevant semantic features over digital wireless infrastructure~\cite{fu2024digitalanalog}. Their subsequent work investigates emergency semantic transmission under strict energy constraints~\cite{fu2025emergency}. While these prior works modify source encoding, our relay performs selective filtering on already packetized tiles directly at an outgoing bottleneck link.

\subsection{Network-side selective preservation}
Our packet filtering mechanism builds upon the concept of in-network data trimming. Packet Wash selectively discards structured chunk headers and payloads based on in-flight content significance~\cite{li2019packetwash}. T\"uker et al. realize this process at an edge network function for layered video streaming, trimming packet chunks according to real-time bandwidth and video frame hierarchy~\cite{tuker2024trimming}. Unlike layered video, where significance is derived from fixed encoding syntax, our scorer extracts semantic relevance directly from raw image pixels inside each packet. Each packet carries an individual spatial tile; the relay's admission gate either accepts or drops that packet in its entirety. The ground receiver reconstructs delivered tiles at their original coordinates and fills missing tiles with neutral black. DINA establishes packet-level semantic adaptation and coordinate-based reconstruction~\cite{dina2026}. Building on this execution model, this work develops full-image-supervised, tile-local BNN scoring and separates immediate fixed or adaptive admission from periodic threshold control.

\subsection{Programmable admission and resource control}
Programmable data planes provide flexible mechanisms for packet scheduling and buffer management. PIFO demonstrates programmable rank-based packet scheduling at line rate~\cite{sivaraman2016pifo}, while OpenQueue formalizes programmable buffer architectures and value-based pushout policies~\cite{kogan2017openqueue}. SP-PIFO approximates rank ordering using strict-priority queues~\cite{alcoz2020sppifo}. AIFO uses the relative ranks of recent packet arrivals to determine admission for a single FIFO queue~\cite{yu2021aifo}, and PACKS jointly coordinates scheduling and admission by tracking packet ranks and queue occupancy~\cite{alcoz2025packs}. These platforms establish how computed packet priorities can govern finite-buffer service. In our architecture, packet priority is derived from an onboard neural task model operating directly on application pixels.

Dynamic threshold adaptation also has precedents in congestion control. PRED stabilizes data-center queues by dynamically adjusting Random Early Detection (RED) thresholds via coupled flow and queue control~\cite{du2025pred}. Whereas PRED targets flow-level fairness and completion times, our threshold operates on task-specific retention scores, optimized against downstream classification loss. Our evaluation contrasts proactive pre-queue admission with minimum-score reactive pushout: the former rejects unpromising packets before they enter the buffer, while the latter only evicts packets after buffer capacity is exhausted.

Task-driven adaptation also operates at the encoder. Fu et al.'s TasCom combines generative joint source-channel coding with an adaptive coding controller that prioritizes semantic features according to their contributions to downstream tasks~\cite{fu2026tascom}. This connects task relevance to bandwidth allocation during encoding. At the relay, our controller maps available service capacity to a cached admission threshold for already packetized tiles.

\subsection{Inference in the packet path}
Executing machine learning inference within network data paths has gained significant traction. N3IC maps binary neural networks onto SmartNICs for line-rate traffic classification and anomaly detection~\cite{siracusano2022n3ic}. Brain-on-Switch executes recurrent models in switch data planes for traffic analysis while offloading complex inference off-switch~\cite{yan2024brain}. Gallego-Madrid et al. integrate machine-learning traffic inspection into eBPF/XDP on commodity Linux servers~\cite{gallego2024ebpf}. CATO jointly optimizes inference accuracy and system pipeline overhead for ML-based traffic monitoring~\cite{wan2025cato}. These systems demonstrate that compact neural architectures can run efficiently in the packet path. In our design, the model inspects image pixels rather than packet headers, using packed binary kernels inside an AF\_XDP user-space worker.

Stateful packet processing and transport protocols introduce distinct resource requirements. State-compute replication parallelizes stateful network functions across multiple cores~\cite{xu2025state}, while MTP provides custom transport reliability and congestion management for in-network computing~\cite{ji2025mtp}. Our design partitions computation into stateless packet-local scoring and bounded node-local state tracking. This separation ensures that packet-rate inference and periodic policy adaptation have distinct, well-contained computational budgets.

\subsection{Task attribution, local students, and policy learning}
Assigning visual importance to image regions is a well-studied problem. RISE calculates region significance by sampling randomized masks~\cite{petsiuk2018rise}, and FastSHAP amortizes Shapley-value estimation with an explainer neural network~\cite{jethani2022fastshap}. Differentiable patch selection (DPS) provides an end-to-end differentiable framework for identifying informative image patches during recognition~\cite{cordonnier2021dps}. Knowledge distillation~\cite{hinton2015distill} and generalized distillation~\cite{lopezpaz2016distillation} allow transferring rich representational capacity from complex teachers into compact students. Binary neural networks~\cite{courbariaux2016bnn} and ReActNet~\cite{liu2020reactnet} establish effective quantization and training techniques that replace arithmetic floating-point operations with bitwise operations. We combine these methods to distill global spatial attention into a student BNN that operates strictly on single tiles.

For threshold control, reinforcement learning and bandit formulations provide classical decision mechanisms: Q-learning~\cite{watkins1992q}, Deep Q-Networks (DQN)~\cite{mnih2015dqn}, linear contextual bandits (LinUCB)~\cite{li2010linucb}, and cost-sensitive policy learning~\cite{ross2014cost}. We instantiate these methods as control baselines over a shared action set. In contrast to complex state-based value approximations, our adaptive policy learns a compact, monotonic capacity-to-threshold curve that guarantees predictable behavior and instantaneous lookup during link transitions.

\section{System Design}
\label{sec:design}
\subsection{Spatial packets and receiver reconstruction}
The image source partitions each captured frame into $16\times16$ RGB tiles and transmits them in raster scan order. Each tile contains 768 payload bytes and fits entirely within a single UDP datagram. Packet metadata headers specify the mission task identifier, object sequence ID, tile coordinates $(x,y)$, canvas geometry, and pixel format. As packets arrive at the ground receiver, they are placed at their designated canvas coordinates. When the task deadline expires, the receiver fills all missing tile locations with neutral black and forwards the reconstructed canvas to the downstream task model for inference.

\begin{figure}[!htbp]
\centering
\begin{tikzpicture}[font=\footnotesize,>=Latex,
box/.style={draw,rounded corners=2pt,text width=2.05cm,minimum height=0.80cm,
align=center,inner sep=3pt,fill=white},arr/.style={->,semithick}]
\node[box] (src) at (0,0) {Source\\tile / UDP};
\node[box] (bnn) at (2.65,0) {Tile-local BNN\\pixels $\rightarrow\score$};
\node[box] (cmp) at (5.30,0) {Cached gate\\$\score\geq\gate_h$};
\node[box] (q) at (7.95,0) {FIFO\\egress service};
\node[box] (dst) at (10.60,0) {Receiver\\fill + YOLO};
\node[box,fill=blue!5] (cp) at (5.30,1.55) {Local control\\$\gate_h=\pi(C_h)$};
\node[box,fill=blue!5] (fact) at (7.95,1.55) {Egress state\\$C_h$, arrivals, queue};
\node[box,fill=red!5,text width=1.45cm,minimum height=0.50cm] (drop) at (5.30,-1.15) {Discard};
\coordinate (statstop) at (7.95,2.65);
\draw[arr] (src)--(bnn);
\draw[arr] (bnn)--(cmp);
\draw[arr] (cmp)--(q);
\draw[arr] (q)--(dst);
\draw[arr] (cmp)--node[right]{$\score<\gate_h$}(drop);
\draw[arr] (fact)--(cp);
\draw[arr] (cp)--node[right]{200 ms}(cmp);
\draw[arr,dashed] (bnn.north)--(2.65,2.30)--node[above]{offered-traffic statistics}(7.95,2.30)--(fact.north);
\draw[arr,dashed] (q.north)--(fact.south);
\begin{scope}[on background layer]
\node[draw,dashed,rounded corners=2pt,fill=gray!3,fit=(bnn)(cmp)(q)(cp)(fact)(drop)(statstop),
inner sep=0.20cm,label={[anchor=south west]north west:Intermediate network node}] {};
\end{scope}
\end{tikzpicture}
\caption{The intermediate node scores each arriving tile, reads the cached threshold, and applies admission before FIFO queueing. Local control publishes threshold updates from egress observations.}
\label{fig:architecture}
\end{figure}
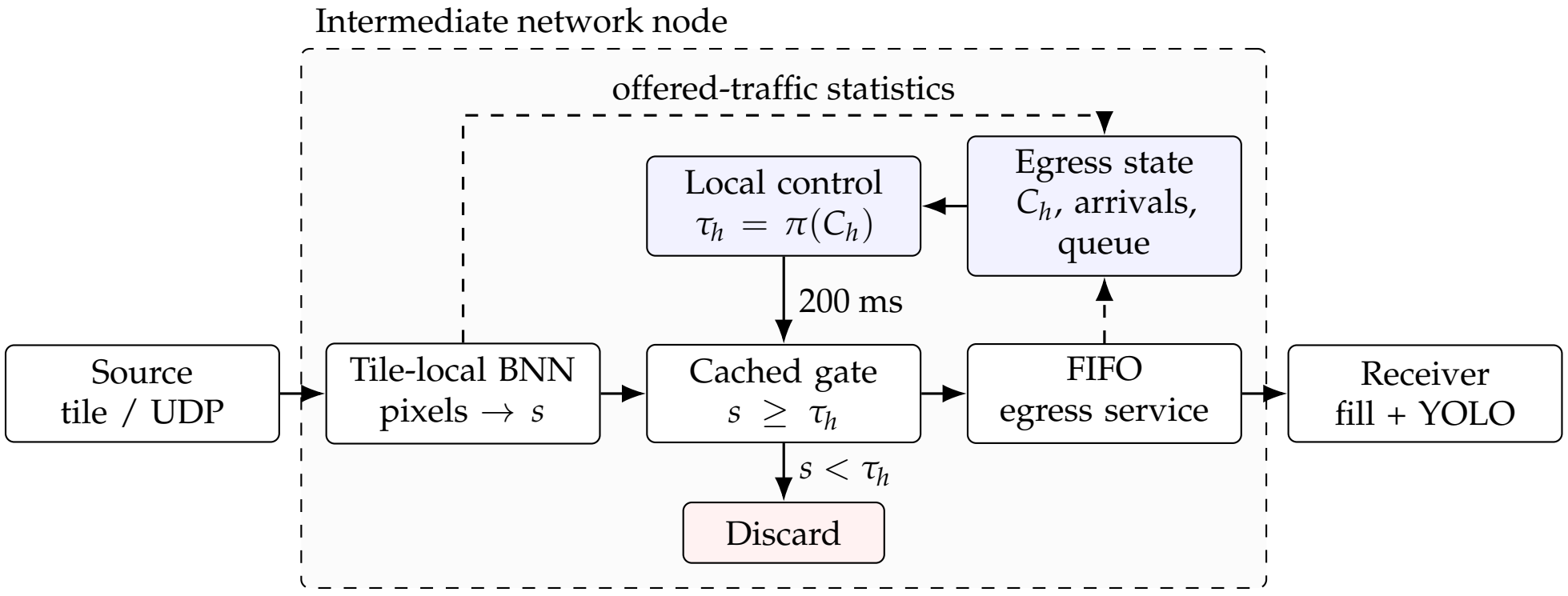

Figure~\ref{fig:architecture} illustrates the scoring and admission pipeline at the intermediate relay node. The local controller tracks the egress service budget $C$, which represents the effective service rate (in bits/s) allocated to the image stream. When the link is dedicated to image transmission, $C$ equals the physical egress bandwidth; under multi-tenant sharing, $C$ represents the provisioned rate share. Bounded arrival statistics and queue occupancy metrics are maintained to support state-aware control. Crucially, tile coordinates and object IDs are retained strictly for ground reconstruction, while the BNN scorer inspects only the raw tile pixels.

\subsection{A common task score scale}
For a given visual task $\task$, the BNN generates a raw scalar preference $g_{\task}(x)$ from tile $x$. We express its output on a shared percentile scale using the empirical cumulative distribution function (CDF) over training tiles, denoted as $F_{\task}^{\mathrm{train}}$. This monotonic mapping gives thresholds a reproducible task-wide numerical interpretation; task relevance is learned through the receiver-supervised scorer and evaluated through receiver performance. We map this percentile rank to an integer score $\score(x) \in \{0, \dots, 1000\}$:
\begin{equation}
\begin{aligned}
u(x)&=F_{\task}^{\mathrm{train}}\!\left(g_{\task}(x)\right),\\
\score(x)&=\lfloor 1000u(x)\rfloor\in\{0,\ldots,1000\}.
\end{aligned}
\label{eq:score}
\end{equation}
Under this calibration, an integer score of $\score(x) = 750$ places its raw model output at approximately the 75th percentile of the training-tile score distribution. The node controller publishes an integer admission threshold $\gate \in \{0, \dots, 1001\}$. Setting $\gate = 0$ admits all arriving packets unconditionally, whereas $\gate = 1001$ enforces complete packet suppression. For readability, all subsequent plots normalize thresholds to $\gate/1000$.

\subsection{Immediate admission and periodic control}
To prevent bufferbloat and queuing delay, our system performs proactive pre-queue gating. When packet $p$ arrives during control interval $h$, the worker executes:
\begin{equation}
A_h(x)=\mathbf{1}\{\score(x)\geq\gate_h\}.
\label{eq:admission}
\end{equation}
If $\score(x) < \gate_h$, the packet is immediately dropped at the ingress interface---even when the egress FIFO queue has ample free capacity. Packets satisfying $\score(x) \geq \gate_h$ enter the FIFO buffer for standard first-come, first-served transmission.

Threshold updates occur at a decoupled control interval $\Delta = 200$\,ms. For fixed admission, the controller persistently enforces $\gate_h = \gate^\star$, where $\gate^\star$ is tuned via validation. For adaptive admission, the controller queries the learned policy curve $\gate_h = \pi(C_h)$ using the current service budget $C_h$. In our workload, an image frame comprises 256 tiles transmitted across an initial 256\,ms burst within each 1\,s deadline window. Although the 200\,ms control timer fires five times per second, each transmission burst typically spans only one or two timer tick boundaries, ensuring stable intra-frame admission decisions without high-frequency churning. Algorithm~\ref{alg:admission} summarizes the independently triggered packet and control handlers.

\begin{algorithm}[!htbp]
\caption{Immediate packet admission and periodic threshold publication.}
\label{alg:admission}
\footnotesize
\textbf{Packet handler: tile packet $p$ arrives at egress $e$.}
\begin{algorithmic}[1]
\STATE Parse the tile $x$ and reconstruction metadata.
\STATE $\score\gets\lfloor1000F_{\task}^{\mathrm{train}}(g_{\task}(x))\rfloor$.
\STATE Append bounded arrival statistics.
\STATE Read published $(\gate_e,\mathrm{version}_e)$.
\IF{$\score<\gate_e$}
\STATE Discard $p$.
\ELSE
\STATE Offer $p$ to the egress FIFO.
\ENDIF
\end{algorithmic}
\smallskip
\textbf{Control handler: an independent timer fires every $\Delta$.}
\begin{algorithmic}[1]
\STATE Read current egress observations.
\STATE $\gate_e\gets\gate^\star$ (fixed) or $\pi(C_e)$ (adaptive).
\STATE Publish $(\gate_e,\mathrm{version}_e+1)$.
\end{algorithmic}
\end{algorithm}

\section{Task Feedback and Threshold Learning}
\label{sec:learning}
\subsection{Training a tile-local scorer}
\begin{figure}[!htbp]
\centering
\begin{tikzpicture}[font=\footnotesize,>=Latex,
box/.style={draw,rounded corners=2pt,minimum height=0.78cm,text width=2.30cm,
align=center,inner sep=3pt,fill=white},arr/.style={->,semithick}]
\node[box] (labeled) at (0,3.80) {A. Labeled image\\$I_i,y_i$};
\node[box] (learnselector) at (3.20,3.80) {DPS selector\\$T_{\phi^{(l)}}(I_i)$};
\node[box] (masked) at (6.40,3.80) {Masked canvas\\$\overline M_{\phi^{(l)}}(I_i)\odot I_i$};
\node[box] (receivertrain) at (9.60,3.80) {Frozen YOLO $f$\\task loss};
\draw[arr] (labeled)--(learnselector);
\draw[arr] (learnselector)--(masked);
\draw[arr] (masked)--(receivertrain);
\draw[arr,dashed] (receivertrain.north)--(9.60,4.55)--node[above]{update selector weights}(3.20,4.55)--(learnselector.north);
\node[box] (tiles) at (0,1.30) {B. Tile inputs\\$x_{ij}$};
\node[box] (student) at (3.20,1.30) {Shared tile BNN\\$g_{\task}(x_{ij})$};
\node[box] (group) at (6.40,1.30) {Image-wise\\softmax $p_i$};
\node[box] (loss) at (9.60,1.30) {KL loss\\$D_{\mathrm{KL}}(q_i\Vert p_i)$};
\node[fill=white,inner sep=2pt] (target) at (6.40,2.50) {freeze teachers $\rightarrow$ targets $q_i$};
\draw[arr] (tiles)--(student);
\draw[arr] (student)--(group);
\draw[arr] (group)--(loss);
\draw[arr,dashed] (learnselector.south)--(3.20,2.50)--(target.west);
\draw[arr,dashed] (target.east)--(9.60,2.50)--(loss.north);
\node[box] (packet) at (0,-0.80) {C. Packet\\one tile $x$};
\node[box] (export) at (3.20,-0.80) {Exported BNN\\fixed statistics};
\node[box] (cdf) at (6.40,-0.80) {Task CDF\\raw scalar $\rightarrow\score(x)$};
\node[box] (gate) at (9.60,-0.80) {Cached gate\\$\score(x)\geq\gate_h$};
\draw[arr] (packet)--(export);
\draw[arr] (export)--(cdf);
\draw[arr] (cdf)--(gate);
\draw[arr,dashed] (student.south)--node[right]{export learned weights}(export.north);
\begin{scope}[on background layer]
\node[draw,dashed,rounded corners=2pt,fill=orange!3,fit=(labeled)(learnselector)(masked)(receivertrain),inner sep=0.15cm] {};
\node[draw,dashed,rounded corners=2pt,fill=blue!3,fit=(tiles)(student)(group)(loss),inner sep=0.15cm] {};
\node[draw,dashed,rounded corners=2pt,fill=green!3,fit=(packet)(export)(cdf)(gate),inner sep=0.15cm] {};
\end{scope}
\end{tikzpicture}
\caption{Scorer learning and deployment: (A) global selection from masked-image task loss; (B) tile-local distillation using image-wise supervision; (C) single-tile inference and calibrated admission.}
\label{fig:scorer-training}
\end{figure}
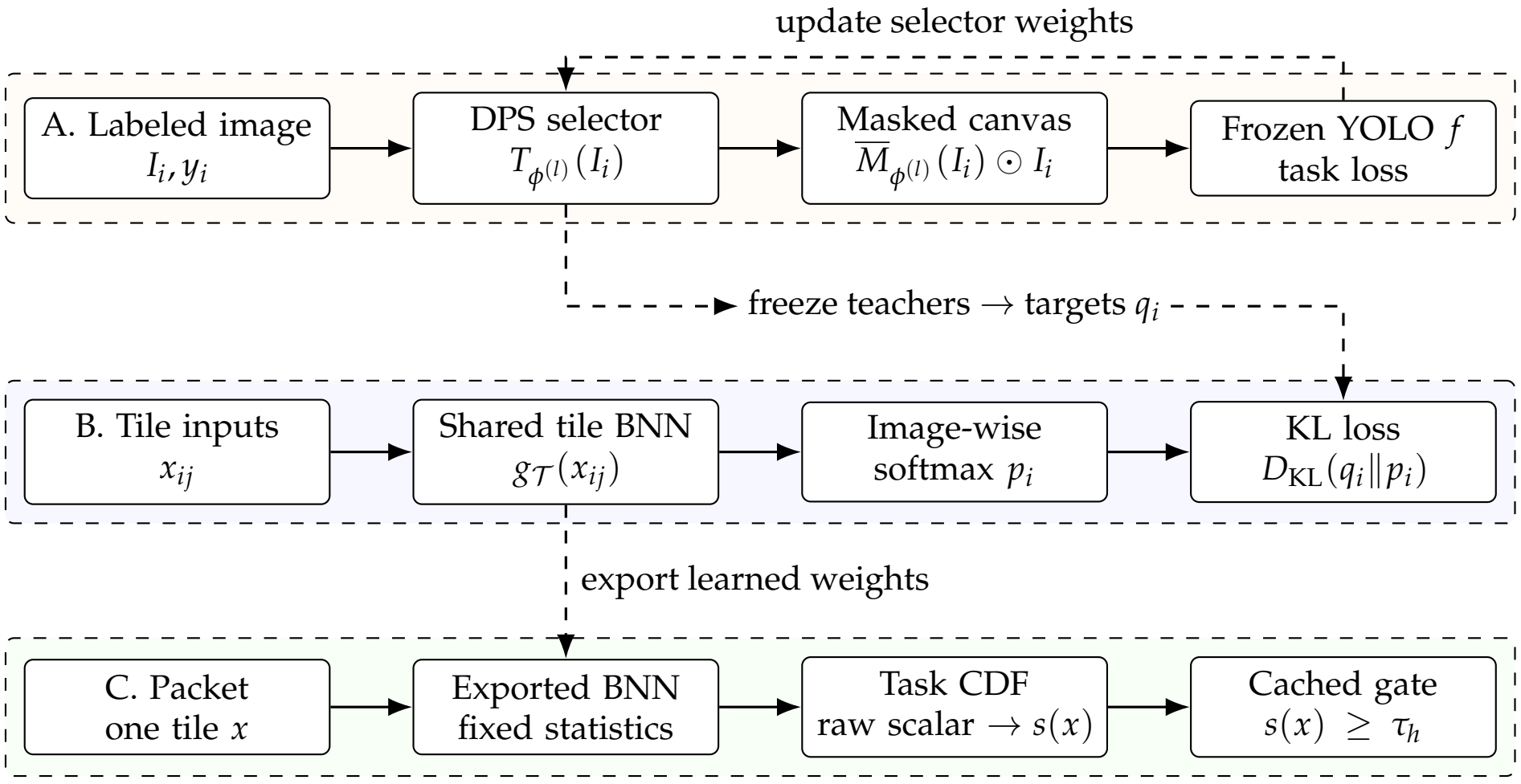

Training the scorer requires transferring global semantic understanding into a lightweight, tile-local student network. While an isolated $16\times16$ tile lacks surrounding visual context, a global teacher can inspect the full image to determine which patches are genuinely vital to downstream inference. As illustrated in Figure~\ref{fig:scorer-training}, our training pipeline operates in three distinct phases:
\begin{enumerate}
\item \emph{Global selector training}: We fine-tune the receiver model $f$ on complete labeled images and freeze its weights. Three global patch selection teachers $T_{\phi^{(l)}}$ (initialized with ResNet-18 backbones) are trained using Differentiable Patch Selection (DPS)~\cite{cordonnier2021dps}. Each teacher inspects the resized full canvas ($128\times128$) and generates a $16\times16$ continuous patch-importance grid. A perturbed top-$k$ operator selects $k_i = \lfloor 0.1 |V_i| \rfloor$ positions (where $V_i$ denotes the set of valid, non-padded spatial tile indices in image $I_i$), zero-masking non-selected tiles. Across 500 Gaussian perturbations, we obtain a differentiable mask $\overline{M}_{\phi^{(l)}}(I_i)$ and optimize selector parameters $\phi^{(l)}$ to minimize receiver classification cross-entropy:
\begin{equation}
\mathcal L_{\mathrm{select}}^{(l)}(\phi^{(l)})
=-\frac{1}{N}\sum_i\log f_{y_i}
\left(\overline M_{\phi^{(l)}}(I_i)\odot I_i\right).
\label{eq:selector-training}
\end{equation}
\item \emph{Ensemble target generation}: We freeze the three trained teachers (seeds 11, 22, 33) and convert their continuous outputs into percentile ranks $r_{ij}^{(l)} \in [0,1]$ across all valid positions $V_i$. Averaging across the teachers yields a smooth target distribution with temperature $T_d = 0.1$:
\begin{equation}
q_{ij}=\frac{1}{3}\sum_{l=1}^{3}
\frac{\exp(r_{ij}^{(l)}/T_d)}{\sum_{k\in V_i}\exp(r_{ik}^{(l)}/T_d)}.
\label{eq:teacher-target}
\end{equation}
\item \emph{Tile-local student distillation}: The BNN student $g_{\task}$ receives only the raw 768 RGB bytes of a single tile. Spatial coordinates are omitted so that the shared scorer maps tile pixels to a score without explicit dependence on canvas position. During offline training, scalar outputs across tiles of the same frame are grouped via an image-level softmax:
\begin{equation}
p_{ij}=\frac{\exp(g_{\task}(x_{ij})/T_d)}
{\sum_{k\in V_i}\exp(g_{\task}(x_{ik})/T_d)}.
\label{eq:student-training-distribution}
\end{equation}
The student minimizes the Kullback--Leibler (KL) divergence with temperature $T_d = 0.1$:
\begin{equation}
\loss_{\mathrm{tile}}=\frac{1}{N}\sum_i\sum_{j\in V_i}
q_{ij}\log\frac{q_{ij}}{p_{ij}}.
\label{eq:distill}
\end{equation}
\end{enumerate}
Importantly, the image-wide softmax in Equation~\eqref{eq:student-training-distribution} exists solely within the offline loss function. During deployment, the exported BNN processes each arriving packet entirely in isolation, requiring zero inter-packet state or synchronization.

The student network architecture thresholds each RGB color channel at 64, 128, and 192, generating nine binary channels. Two $3\times3$ binary convolutional layers (the second with stride 2) produce 16 feature maps. Binary hidden activations are pooled via channel-wise mean and max into a 32-dimensional vector, which feeds a scalar readout head (Table~\ref{tab:scorer}). Training applies straight-through gradient estimation~\cite{courbariaux2016bnn} in two 30-epoch stages: first binarizing activations, and subsequently binarizing both activations and convolutional weights~\cite{liu2020reactnet}. The model checkpoint is selected by validation cross-entropy after retaining the top 10\% of scored tiles.

\begin{table}[!htbp]
\centering\small
\caption{Tile scorer training and export configuration.}\label{tab:scorer}
\begin{tabularx}{\columnwidth}{lX}
\toprule Item & Configuration \\
\midrule
Receiver $f$ & Fine-tuned on complete images; frozen during selector and student training. \\
Selection teachers & Three global DPS selectors trained on masked-image receiver loss; frozen rank distributions supervise the student. \\
Student input & One $16\times16$ RGB tile; nine threshold-coded channels; shared weights across tiles. \\
Network & $9\!\rightarrow\!16\!\rightarrow\!16$, $3\times3$ binary convolutions, second stride 2; mean/max pooling; 32-input readout. \\
Objective & KL divergence, $T_d=0.1$. \\
Optimization & Adam; 30+30 epochs; learning rates $10^{-3}$ and $10^{-4}$; batch 16 images. \\
Selection & Validation partial-image CE; selected staged-22, epoch 50. \\
Export & 3,697 parameters; fixed normalization; packed binary kernels; task-wide training score calibration. \\
\bottomrule
\end{tabularx}
\end{table}

\subsection{Receiver loss and queue-service pressure}
Threshold learning evaluates the quality of the image reconstructed at the ground terminal. For an emitted source image $I_i$ of class $y_i$, let binary mask $M_i$ denote the spatial tiles delivered before deadline $d_i = t_i + T_r$. The cutoff reconstruction is $\widetilde I_i = M_i \odot I_i$. The frozen receiver yields cross-entropy loss $\ell_i = -\log f_{y_i}(\widetilde I_i)$. For our balanced two-class fire detection task, the aggregate classification loss is:
\begin{equation}
\loss_{\mathrm{bal}}=\frac{1}{2}\sum_{c\in\{0,1\}}\frac{1}{N_c}\sum_{i:y_i=c}\ell_i.
\label{eq:taskloss}
\end{equation}
To quantify queue workload, we estimate the drain time $8b_h/C_h$ for queue backlog $b_h$ (in bytes) under service rate $C_h$. Its normalized excess beyond a soft target latency $T_q$ is:
\begin{equation}
z_h=\frac{[8b_h/C_h-T_q]_+}{T_q}.
\end{equation}
Integrating $z_h$ trapezoidally over control intervals gives the sampled excess queue pressure:
\begin{equation}
\widehat Q_{\mathrm{exc}}=\frac{1}{T_{\mathrm{obs}}}
\sum_h\frac{\Delta}{2}\left(z_h^-+z_h^+\right),
\label{eq:queue}
\end{equation}
where $z_h^-$ and $z_h^+$ are evaluated via Equation~(8) using the queue backlogs $b_h^-$ and $b_h^+$ at the start and end of control interval $h$, respectively, and $T_{\mathrm{obs}}$ extends from the first image emission to the last image cutoff. We set $T_q = 0.75$\,s and balance task loss against queue pressure via:
\begin{equation}
J=\loss_{\mathrm{bal}}+\lambda\widehat Q_{\mathrm{exc}},\qquad\lambda=1.
\label{eq:objective}
\end{equation}

\subsection{Learning a capacity-conditioned curve}
With the BNN frozen, the controller maps service budget $C$ to threshold $\gate$ through finite empirical-risk minimization with monotonicity constraints.

The monotonicity constraint makes admission more permissive as capacity increases: higher capacity selects the same or a lower threshold and therefore admits a superset of tiles for a fixed score stream.

We define a discrete action set:
\begin{equation}
\mathcal A=\{0,500,750,850,900,950,980,1001\}.
\end{equation}
Across four representative training capacities $C_j \in \{0.2, 0.5, 1.0, 2.5\}$\,Mbps, candidate thresholds are applied across complete image streams. Averaging over $K$ runs yields empirical cost $\widehat J_{j,a}$:
\begin{equation}
\widehat J_{j,a}=\frac{1}{K}\sum_{k=1}^{K}
\left(\loss_{\mathrm{bal},j,a,k}+\lambda\widehat Q_{\mathrm{exc},j,a,k}\right).
\label{eq:empirical}
\end{equation}
We then solve for the optimal monotonic sequence:
\begin{equation}
\begin{aligned}
\min_{a_1,\ldots,a_m\in\mathcal A}\quad &\sum_{j=1}^{m}\widehat J_{j,a_j}
\\ \mathrm{s.t.}\quad &a_{j+1}\leq a_j,\qquad j=1,\ldots,m-1.
\end{aligned}
\label{eq:curve}
\end{equation}
With $m=4$ capacity points and $|\mathcal{A}|=8$ candidate actions, the number of non-increasing monotonic sequences equals the multiset combination $\binom{|\mathcal{A}|+m-1}{m} = \binom{11}{4} = 330$. We evaluate all 330 candidate sequences exhaustively. Ties are broken by total threshold index and lexicographic ordering to favor more permissive filtering.

To handle arbitrary operational capacities, the node stores the four resulting $(C_j, a_j)$ pairs and applies logarithmic interpolation in $\log_2 C$:
\begin{equation}
\begin{aligned}
\alpha&=\frac{\log_2 C-\log_2 C_j}{\log_2 C_{j+1}-\log_2 C_j},\\
\pi(C)&=\operatorname{near}_{\mathcal A}\!\left((1-\alpha)a_j+\alpha a_{j+1}\right).
\end{aligned}
\label{eq:interpolation}
\end{equation}
Ties in $\operatorname{near}_{\mathcal A}$ round down to the lower threshold. Capacities outside $[0.2, 2.5]$\,Mbps clip to the nearest endpoint.

From an operational perspective, the runtime overhead of enforcing this policy splits naturally across timescales. Raising threshold $\gate$ creates nested subsets of admitted packets, monotonically reducing offered byte volume. Meanwhile, for an offered packet arrival rate $r_p$ and mean scoring execution time $t_s$, the serial CPU scoring load is:
\begin{equation}
\eta_{\mathrm{score}}=r_pt_s.
\label{eq:compute}
\end{equation}
Because every incoming packet must be evaluated, the scoring load scales linearly with offered traffic rate, whereas the threshold control overhead is strictly bounded by $1/\Delta$.

\section{Implementation}
\label{sec:implementation}
\subsection{Packed binary inference}
The exported BNN model contains 3,697 parameters and occupies only 5,096 bytes of memory, including its calibration lookup table. Binary activations and convolutional weights are bit-packed into machine words. For two bit-vectors $v$ and $w$, their inner product over valid convolution positions is:
\begin{equation}
\langle v,w\rangle=n_{\mathrm{valid}}-2\operatorname{popcount}((v\oplus w)\land m),
\end{equation}
where $m$ masks zero-padding boundaries and $n_{\mathrm{valid}} = \operatorname{popcount}(m)$ is the number of valid unpadded positions. Batch normalization offsets and sign thresholds are folded into static integer comparison thresholds. Vector dispatch uses native x86 POPCNT or AVX-512 VPOPCNTDQ instructions, with the vector kernel executing eight convolution channels simultaneously.

Channel pooling produces 32 readout features. Weights and pooled activations are accumulated in FP64 and rounded to FP32 to ensure deterministic logit generation. An array of 1,000 precomputed calibration cutpoints implements the empirical-CDF lookup in Equation~\eqref{eq:score} via binary search. Export validation compares 1,024 real tiles against the model graph. A separate check scores 128 tiles individually and in reversed batch order, with a maximum raw-score difference of $1.2\times10^{-7}$.

\subsection{Packet path and control interface}
The packet processing pipeline is implemented in C using Linux AF\_XDP sockets~\cite{kernelafxdp}. Arriving UDP packets are redirected into user space at the network device driver. The worker parses the tile header, computes the BNN score, and compares it against the cached threshold $\gate$. Admitted packets are placed into the egress FIFO queue, while rejected packets are instantly freed.

The Docker runtime contains the native scorer and packet-driven admission module. The network-policy comparisons use a native C component simulation with virtual link service and periodic control. Frozen native tile outputs and per-packet measured service times are replayed; the causal clock charges scoring before admission and publishes thresholds every 200\,ms. The egress bottleneck is modeled via a token-bucket rate limiter with a configurable byte queue. When the queue overflows, the baseline random drop mechanism uniformly selects a victim from the queued packets and the incoming packet. The score-aware protection baseline instead scans buffered packets to drop the lowest-scoring tile. Crucially, while this protection implementation uses an $O(N)$ victim search across queue depth $N$, our proactive admission gate performs a single $O(1)$ scalar threshold comparison before queue entry.

All quantitative experimental plots were rendered directly in Python from empirical execution logs.

\section{Evaluation}
\label{sec:evaluation}
\subsection{Experimental setup}
Table~\ref{tab:setup} parameterizes the single-bottleneck component simulation of a variable-rate image downlink. The workload consists of 4,469 visible-light fire/non-fire images with image-level labels, partitioned by source clusters into 2,985 training, 741 validation, and 743 evaluation images. Source groups share a parent-image identifier; reviewed same-source groups are merged into clusters kept within one partition. Source-cluster and resized-pixel hash checks verify the split. The evaluation partition contains 337 fire and 406 non-fire images from 130 source clusters. Scorer distillation and controller curve evaluation sample balanced subsets of 1,024 training and 256 validation images from their respective partitions to bound offline trajectory rollout time.

The downstream receiver uses a YOLO11n-cls classifier fine-tuned from ImageNet initialization (AdamW, learning rate $10^{-4}$, weight decay $10^{-4}$, batch size 64). Fine-tuning uses complete images with random horizontal flipping ($p=0.5$). Once selected, the receiver is frozen and serves as the common task model for DPS selector training, BNN distillation, threshold learning, and all network evaluations.

Images are letterboxed to $256\times256$ pixels, yielding 256 tiles of $16\times16$ RGB pixels per frame. Tiles are transmitted at 1\,ms intervals, resulting in a 256\,ms transmission burst per 1\,s image cycle. Packets use a two-segment SRv6 encapsulation (974 bytes on the wire), generating an average load of 1.995\,Mbps and peak burst of 1,000 packets/s. Propagation delay is set to 20\,ms, and the task deadline is 1\,s after frame emission. Undelivered tiles default to neutral black.

\begin{table}[!htbp]
\centering\small
\caption{Component experiment configuration.}\label{tab:setup}
\begin{tabularx}{\columnwidth}{lX}
\toprule Parameter & Value \\
\midrule
Tile / canvas & $16\times16$ RGB24 / $256\times256$. \\
Packet payload / frame & 768 / 974 bytes. \\
Source timing & 1\,ms between tiles; 1\,s between images. \\
Task cutoff / propagation & 1\,s / 20\,ms. \\
Queue size & One second of link service; minimum 4,096 bytes; physical cap 4\,MiB. \\
Token burst / control period & 2,048 bytes / 200\,ms. \\
Main capacities & $[2.5,1,0.5,0.2,2.5]$\,Mbps, 4\,s per phase. \\
Interpolation capacities & $[1.5,0.75,0.35,0.2,2.5]$\,Mbps, 4\,s per phase. \\
Replication & Five paired phase offsets; seeds 11, 22, 33 for learned policies. \\
\bottomrule
\end{tabularx}
\end{table}

The main replay sets the byte limit to one second of current link service, bounded by 4,096 bytes and 4\,MiB. A capacity decrease immediately reduces this limit. In that replay, excess queued packets are removed from the tail for the score-blind capacity-loss variants and by minimum score for queue protection; overflow on subsequent arrivals uses the capacity-loss rule of the selected method. Packets that miss the image deadline remain eligible for transmission, but contribute no pixels to that image's deadline reconstruction. Controllers read the exact configured current service rate at each update; capacity-estimation error and feedback delay are not included.

Main capacity phases alternate between 2.5, 1.0, 0.5, and 0.2\,Mbps every 4\,s. The recorded native scoring service time is applied to each offered packet in the replay. All compared policies share identical packet arrival sequences, channel traces, and random seeds. Statistical intervals represent 95\% bootstrap confidence intervals computed over 2,000 resamplings of the 130 source clusters.

\subsection{Scorer diagnosis}
Before evaluating dynamic network execution, we validate the offline discriminative capacity of the BNN scorer. Table~\ref{tab:scorer-diagnosis} evaluates receiver classification when retaining only the top $\lfloor r|V_i|\rfloor$ scored tiles per image and black-filling the remainder.

\begin{table}[!htbp]
\centering\small
\caption{Receiver classification under offline tile retention. Fractions refer to content-bearing tiles; all selectors use matched budgets, the same reconstruction, and the same frozen receiver. BAcc is balanced accuracy. Underlining marks the highest accuracy across selectors at each budget, including ties; all classification metrics are higher-is-better.}\label{tab:scorer-diagnosis}
\begin{tabularx}{\columnwidth}{@{}r *{5}{>{\centering\arraybackslash}X}@{}}
\toprule \shortstack{Tile budget\\(\%)} & \shortstack{Random\\acc. (\%)} & \shortstack{BNN\\acc. (\%)} & \shortstack{BNN\\BAcc (\%)} & \shortstack{BNN fire\\recall (\%)} & \shortstack{Teacher\\acc. (\%)} \\
\midrule
5 & 55.05 & 74.02 & 71.42 & 43.32 & \underline{81.97} \\
10 & 56.26 & 85.33 & 83.95 & 69.14 & \underline{89.50} \\
20 & 58.95 & 91.52 & 90.85 & 83.68 & \underline{93.41} \\
40 & 70.52 & 95.29 & 95.01 & 91.99 & \underline{95.42} \\
100 & \underline{97.44} & \underline{97.44} & 97.46 & 97.63 & \underline{97.44} \\
0 & \underline{54.64} & \underline{54.64} & 50.00 & 0.00 & \underline{54.64} \\
\bottomrule
\end{tabularx}
\end{table}

Under a severe 10\% tile budget, the BNN achieves 85.33\% accuracy and 83.95\% balanced accuracy, vastly outperforming random tile selection (56.26\%) and lagging the unconstrained full-image teacher ensemble (89.50\%) by only 4.17 percentage points. At a 20\% budget, BNN accuracy reaches 91.52\%, narrowing the teacher gap to 1.89 percentage points. At 0\% retention (an all-black canvas), the receiver predicts non-fire for all samples, producing a baseline accuracy of 54.64\% (equal to the non-fire class proportion) and a balanced accuracy of exactly 50.00\%. These results confirm that despite lacking spatial coordinates, the compact BNN successfully extracts salient semantic features.

\subsection{Compared policies and training feedback}
\label{sec:provenance}
We evaluate six distinct policy classes across identical trace conditions:
\begin{itemize}
\item \emph{Fixed threshold (proposed)}: Applies a constant validation-optimized threshold $\gate^\star = 750$.
\item \emph{Learned curve (proposed)}: Executes the monotonic capacity curve $\pi(C)$ learned via Equation~\eqref{eq:curve}.
\item \emph{Q-learning / DQN}~\cite{watkins1992q,mnih2015dqn}: Employs a $108\!\rightarrow\!32\!\rightarrow\!32\!\rightarrow\!8$ neural network mapping five history windows to eight threshold actions, trained via delayed task completion rewards and queue penalties.
\item \emph{Supervised cost regression}~\cite{ross2014cost}: Predicts candidate threshold costs using regression models trained on short-horizon branching rollouts.
\item \emph{Contextual bandit (LinUCB)}~\cite{li2010linucb}: Selects thresholds using linear confidence bounds over the 108-input history space.
\item \emph{Dynamic budget rule}: Estimates byte allowances from service budget and queue occupancy. For $c=C/8$ bytes of service over one second and current queue bytes $b$, the allowance is:
\begin{equation}
a_{\mathrm{bytes}}=[0.9c-[b-0.75c]_+]_+.
\end{equation}
Here, $0.9c$ targets a 90\% link utilization budget, while $0.75c$ corresponds to the backlog accumulated over the soft queue latency target $T_q = 0.75$\,s (i.e., $c \times T_q$).
\item \emph{External baselines}: \emph{Ordinary forwarding} uses FIFO service with score-blind random capacity drops under bandwidth deficits; \emph{Independent queue protection} implements reactive minimum-score pushout upon queue overflow~\cite{kogan2017openqueue}.
\end{itemize}
Table~\ref{tab:training} summarizes the training feedback and deployment inputs across all control policies.

\begin{table}[!htbp]
\centering\small
\caption{Threshold policies: the proposed fixed and adaptive variants and alternative control strategies. Q, supervised cost, and bandit entries cite their underlying learning methods.}\label{tab:training}
\setlength{\tabcolsep}{3pt}
\renewcommand{\arraystretch}{1.12}
\begin{tabularx}{\linewidth}{@{}>{\raggedright\arraybackslash}p{0.18\linewidth} >{\raggedright\arraybackslash}p{0.16\linewidth} >{\raggedright\arraybackslash}X >{\raggedright\arraybackslash}X@{}}
\toprule Policy / source & Deployment input & Training feedback and budget & Selection and execution \\
\midrule
\shortstack[l]{Fixed threshold\\(proposed)} & Constant & Eight candidate thresholds on validation streams. & Minimum validation $J$; one cached value. \\
\shortstack[l]{Learned curve\\(proposed)} & Current capacity & Complete constant-threshold streams; 128 training images and 96 trajectories per seed. & Finite monotone empirical-risk selection; four pairs and interpolation. \\
Q / Q + queue~\cite{watkins1992q,mnih2015dqn} & 108-input local history & Completion-time task rewards; 1,024 training images over 48 epochs plus warm-up. & Validation-selected value network; frozen greedy action. \\
Supervised cost~\cite{ross2014cost} & 108-input local history & Eight branches per sampled state; 200\,ms action and 3\,s horizon; approximately 50.2k receiver predictions per seed. & Cost regression; validation-selected checkpoint; minimum predicted cost. \\
Contextual bandit~\cite{li2010linucb} & 108-input local history & Shared finite branch pool; each state/action pair queried once across eight passes. & Linear confidence-bound fitting; validation-selected coefficients; greedy deployment. \\
Budget rule & Capacity, arrival histogram, queue & One-second histogram of all scored arrivals. & Byte allowance and cached threshold/quota. \\
\bottomrule
\end{tabularx}
\end{table}

\subsection{Task quality and delivery}
\begin{figure}[!htb]
\centering\includegraphics[width=0.96\linewidth]{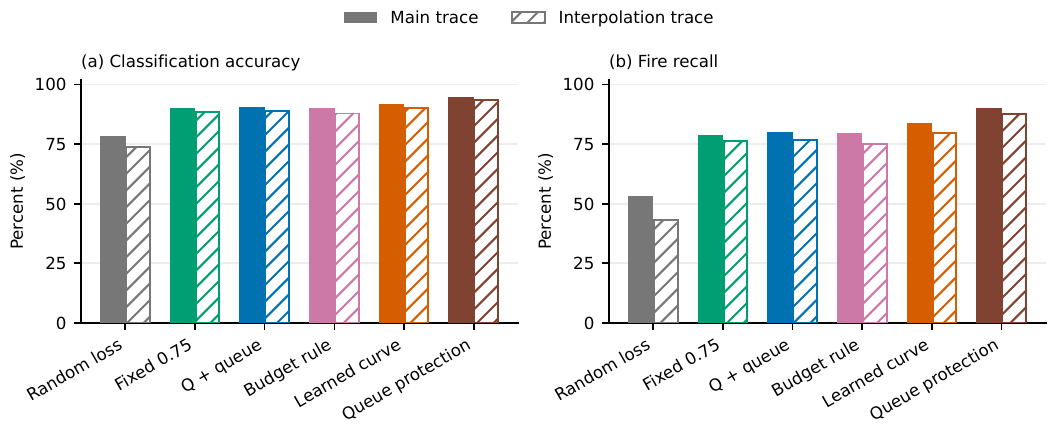}
\caption{Classification accuracy and fire recall. Solid bars show the main trace; hatched bars show the interpolation trace. Values average the evaluated policy trajectories on the 743-image benchmark.}
\label{fig:comparison}
\end{figure}

Table~\ref{tab:main} and Figure~\ref{fig:comparison} report overall performance across the main evaluation trace. Both proposed variants dramatically outperform ordinary score-blind forwarding: fixed admission increases classification accuracy from 77.90\% to 89.53\% (+11.63 pp) and fire recall from 52.64\% to 78.58\% (+25.94 pp); adaptive admission achieves 91.57\% accuracy (+13.67 pp) and 83.58\% recall (+30.94 pp).

Within our admission framework, dynamic adaptation provides an additional 2.04 percentage point gain in accuracy (95\% CI: $[1.10, 3.11]$) and 5.00 percentage points in fire recall over fixed admission. Balanced cross-entropy improves by 0.05613 ($[-0.07784, -0.03749]$). The learned curve also exceeds Q-learning with queue penalty by 1.40 percentage points in accuracy and 3.74 points in recall on this trace.

\begin{table}[!htb]
\centering\small
\caption{Main-trace results. Fixed threshold 0.75 and learned curve are the proposed basic and adaptive variants. Delivery is the fraction of source tiles received by the 1\,s cutoff. Excess queue is the sampled service-pressure metric in Equation~\eqref{eq:queue}; transmitted volume includes tiles arriving after the cutoff. Underlining marks the highest accuracy/recall and lowest CE/excess queue, including ties.}\label{tab:main}
\footnotesize
\setlength{\tabcolsep}{3pt}
\renewcommand{\arraystretch}{1.14}
\begin{tabularx}{\linewidth}{@{}>{\raggedright\arraybackslash}Xrrrrrr@{}}
\toprule
Policy & \shortstack{Accuracy\\(\%)} & \shortstack{Fire recall\\(\%)} & \shortstack{Balanced\\CE} & \shortstack{Delivery\\(\%)} & \shortstack{Excess\\queue} & \shortstack{Transmitted\\(\%)} \\
\midrule
Q & 89.80 & 79.41 & 0.2962 & 24.57 & 0.01229 & 25.45 \\
Supervised action cost & 89.97 & 79.33 & 0.2897 & 22.28 & 0.01094 & 23.09 \\
Contextual bandit & 89.82 & 79.09 & 0.3020 & 26.00 & 0.01059 & 26.73 \\
Q + queue penalty & 90.17 & 79.84 & 0.2883 & 18.55 & 0.01088 & 19.25 \\
Supervised + queue penalty & 90.01 & 79.25 & 0.2952 & 20.65 & \underline{0.00996} & 21.36 \\
Bandit + queue penalty & 89.81 & 79.31 & 0.2904 & 22.06 & 0.01020 & 22.68 \\
Fixed threshold 0.75 & 89.53 & 78.58 & 0.2816 & 15.47 & 0.01428 & 16.31 \\
Capacity-budget rule & 89.56 & 79.29 & 0.3014 & 51.05 & 0.01982 & 52.72 \\
Ordinary random capacity loss & 77.90 & 52.64 & 0.7989 & 54.24 & 0.05288 & 57.13 \\
Independent queue protection & \underline{94.32} & \underline{89.67} & \underline{0.1563} & 53.64 & 0.05288 & 57.13 \\
Fixed zero (with scoring) & 77.90 & 52.64 & 0.8001 & 54.24 & 0.05288 & 57.13 \\
Learned curve & 91.57 & 83.58 & 0.2255 & 48.50 & 0.01369 & 49.64 \\
\bottomrule
\end{tabularx}
\end{table}

In addition to on-time delivery, Table~\ref{tab:main} quantifies the reduction in transmitted wire volume. While ordinary forwarding and queue protection transmit 57.13\% of all offered tiles (including delayed arrivals), fixed admission suppresses 71.45\% of this volume (transmitting only 16.31\%), aggressively shielding the bottleneck link at the expense of lower delivery. In contrast, the adaptive learned curve transmits 49.64\% of tiles (a 13.11\% reduction compared to ordinary forwarding) while increasing on-time delivery from the fixed variant's 15.47\% to 48.50\% and accuracy from 89.53\% to 91.57\%, confirming that dynamic threshold adaptation selectively purges non-essential data while preserving task evidence.

Queue protection and proactive admission occupy different operating points. In Table~\ref{tab:main}, protection achieves 94.32\% accuracy and 89.67\% fire recall, versus 91.57\% and 83.58\% for the learned curve. The curve reduces sampled excess queue pressure from 0.05288 to 0.01369, a 74.11\% reduction in the metric of Equation~\eqref{eq:queue}. Equation~\eqref{eq:curve} selects this operating point within the capacity-conditioned threshold family at $\lambda=1$. Queue protection has the lower combined cost in Table~\ref{tab:main} ($0.20918$ versus $0.23919$), whereas admission has the lower queue pressure. Actual packet waiting times are reported separately in the control-period experiment below. The scalar pre-queue gate and FIFO service also avoid the buffered-score search used by our protection implementation.

\begin{figure}[!htb]
\centering\includegraphics[width=0.96\linewidth]{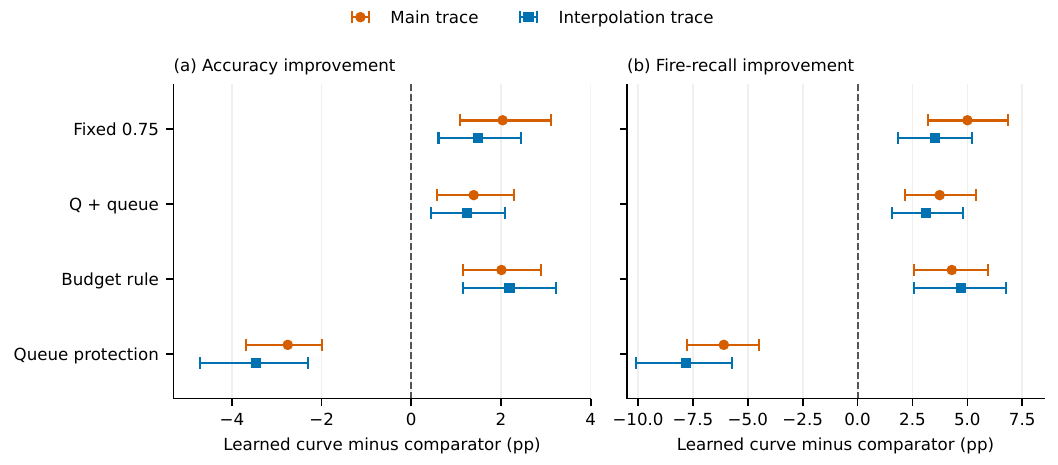}
\caption{Paired accuracy and fire-recall differences between the learned curve and each comparator. Markers show the mean difference; bars show 95\% source-cluster bootstrap intervals. Positive values favor the curve. The same 130 image-source clusters define both traces.}
\label{fig:paired}
\end{figure}

Figure~\ref{fig:paired} confirms these paired differences. Confidence intervals for accuracy and recall gains over fixed admission, Q-learning, and the budget rule remain strictly positive, supporting positive aggregate gains under source-cluster resampling.

\subsection{Capacity degradation and recovery}
Across all training seeds, the learned curve chooses threshold $\gate = 850$ at 0.2\,Mbps, $\gate = 750$ at 0.5\,Mbps, $\gate \in \{500, 750\}$ at 1.0\,Mbps, and $\gate = 0$ at 2.5\,Mbps. These thresholds form an inherently nonincreasing sequence, satisfying the monotonicity constraint in Equation~\eqref{eq:curve}.

\begin{figure}[!htb]
\centering\includegraphics[width=0.56\linewidth]{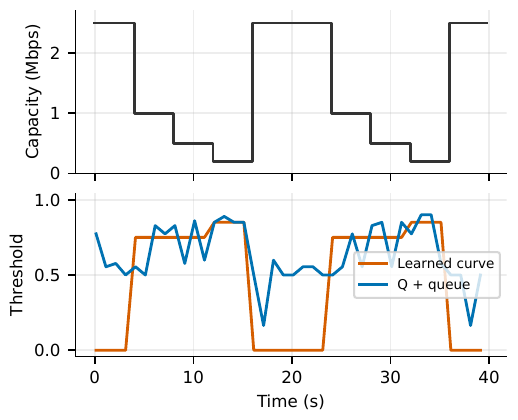}
\caption{Capacity and effective threshold during the first 40\,s, seed 11 and offset zero. The lower panel averages $\gate/1000$ over source-ready tile arrivals in each second.}
\label{fig:response}
\end{figure}

Figure~\ref{fig:response} illustrates dynamic threshold tracking during bandwidth transitions. When capacity recovers to 2.5\,Mbps, the learned curve publishes $\gate = 0$ at the next control update, admitting 100\% of tiles and achieving 97.44\% accuracy. In contrast, Q-learning continues to reject tiles unnecessarily, capping accuracy at 94.70\%.

\begin{figure}[!htb]
\centering\includegraphics[width=0.96\linewidth]{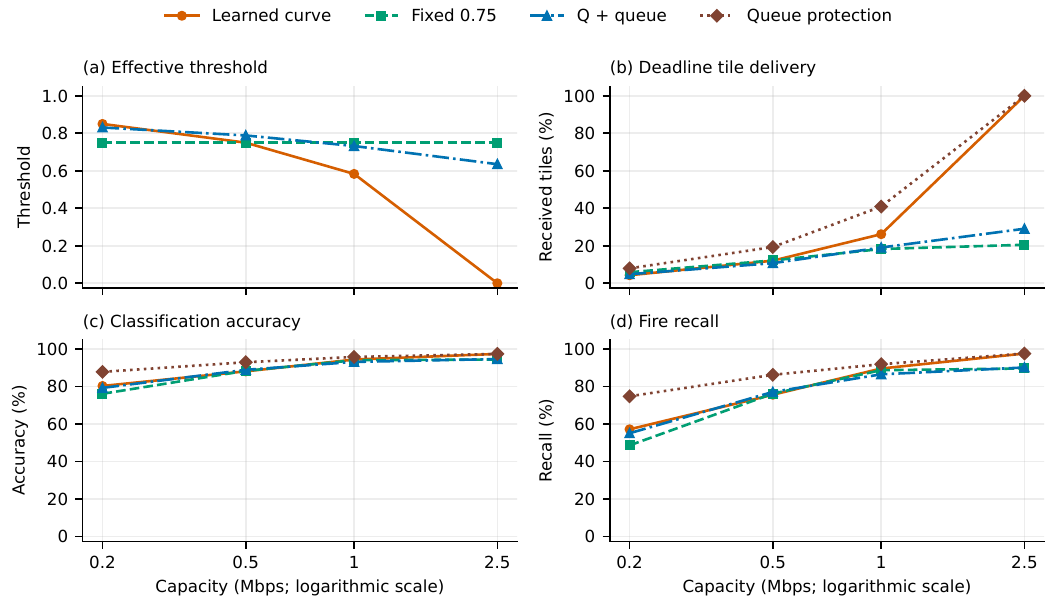}
\caption{Main-trace behavior by capacity. Threshold and tile delivery group packets by capacity at source-ready time; accuracy and recall group images by capacity at image start. Points average trajectories; lines connect the measured capacity groups.}
\label{fig:capacity}
\end{figure}

Conversely, under severe degradation at 0.2\,Mbps, the learned curve raises $\gate$ to 850, increasing accuracy from 76.17\% to 80.34\% and fire recall from 48.64\% to 57.22\% compared with fixed admission (Figure~\ref{fig:capacity}). Tightening the threshold sheds redundant traffic early, favoring high-score evidence among packets offered to the constrained link.

\subsection{Interpolation capacities}
To evaluate generalization to unseen link speeds, we execute an interpolation trace featuring 1.5, 0.75, and 0.35\,Mbps intermediate bandwidths. As shown in Table~\ref{tab:interpolation}, the learned curve reaches 90.00\% accuracy and balanced CE 0.2719, outperforming fixed admission (88.51\% / 0.3137) and Q-learning (88.76\% / 0.3250). The 95\% confidence interval for cross-entropy reduction over fixed admission is $[-0.05987, -0.02659]$. These results support interpolation between the four training anchors at the evaluated intermediate capacities.

\begin{table}[!htbp]
\centering\small
\caption{Interpolation-trace results. Fixed 0.75 and learned curve are the two proposed admission variants. Underlining marks the highest accuracy/recall and lowest CE, including ties.}\label{tab:interpolation}
\begin{tabular}{lrrrr}
\toprule
Policy & Acc. (\%) & Recall (\%) & CE & RX (\%) \\
\midrule
Learned curve & 90.00 & 79.78 & 0.2719 & 34.32 \\
Q + queue & 88.76 & 76.66 & 0.3250 & 15.98 \\
Fixed 0.75 & 88.51 & 76.26 & 0.3137 & 14.39 \\
Budget rule & 87.81 & 75.07 & 0.3476 & 39.56 \\
Random loss & 73.94 & 43.32 & 0.9489 & 42.77 \\
Queue protection & \underline{93.46} & \underline{87.60} & \underline{0.1751} & 42.03 \\
\bottomrule
\end{tabular}
\end{table}

\FloatBarrier
\subsection{Control-period sensitivity}
\begin{figure}[!htbp]
\centering\includegraphics[width=0.98\linewidth]{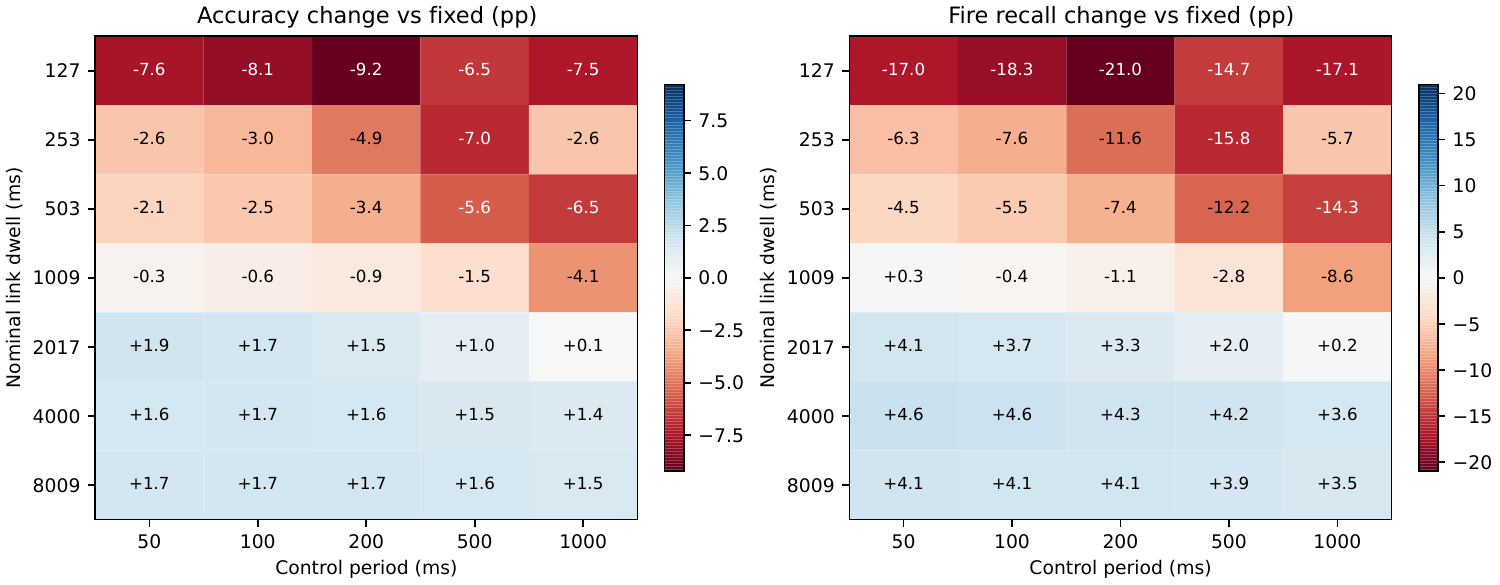}
\caption{Control-period and link-dwell sensitivity. Cells show learned-curve accuracy and fire-recall differences from fixed admission, in percentage points.}
\label{fig:period}
\end{figure}

We systematically vary the control update period $\Delta \in \{50, 100, 200, 500, 1000\}$\,ms across nominal link dwell times ranging from 127\,ms to 8,009\,ms. Figure~\ref{fig:period} displays the resulting sensitivity matrix.

At the default 200\,ms control period and dwell times of 2,017--8,009\,ms, the learned curve outperforms fixed admission by 1.47--1.66 percentage points in accuracy and 3.3--4.3 points in fire recall. At 4,000\,ms dwell, the mean per-trajectory 95th-percentile queue wait among transmitted tiles is 716.6\,ms for the learned curve, compared with 791.6\,ms for fixed admission and 855.0\,ms for queue protection. The curve therefore reduces this 95th-percentile waiting time by 16.2\% relative to queue protection, where individual packet wait is measured from scoring completion to link departure (including late-arriving tiles).

Under extremely rapid channel shifts (dwell times of 127--503\,ms), fixed admission yields higher accuracy. Capacity changes several times within the 1\,s image deadline, so the current observation represents only part of the service available to that image. Shortening $\Delta$ to 50\,ms does not reverse the observed accuracy ordering. The evaluated curve is therefore most effective in the tested multi-second dwell configurations.

\subsection{Computation cost}
Table~\ref{tab:compute} reports measurements on an Intel Xeon Platinum 8455C running Linux, with an AVX-512 native C scorer and a CPython 3.10.12 experiment driver. The profile contains 517,888 serial single-tile calls, timed using C \texttt{clock\_gettime(CLOCK\_MONOTONIC)} around packet parsing, BNN inference, and score mapping. Mean service time is 11.53\,$\mu$s (p99: 12.97\,$\mu$s), corresponding to 1.15\% serial scoring load at 1,000 packets/s. Native curve lookup averages 32\,ns over ten timing loops of $10^6$ calls per seed. The Python-to-C path averages 3.6\,$\mu$s over 10,000 calls per seed timed with \texttt{perf\_counter\_ns}, or about 18\,$\mu$s per second at 200\,ms updates. These measurements separate packet-scoring service from periodic control; the component clock models link service, while AF\_XDP ring handling and NIC transmission lie outside this timing profile.

\begin{table}[!htbp]
\centering\small
\caption{Measured scorer and policy-selection costs.}\label{tab:compute}
\begin{tabularx}{\columnwidth}{l r X}
\toprule Operation & Time & Invocation \\
\midrule
Native score service, mean & 11.53\,$\mu$s & Each scored tile. \\
Native score service, p99 & 12.97\,$\mu$s & 517,888-call profile. \\
Native curve selector, mean & 32\,ns & One action per control event. \\
Python-to-C selector, mean & 3.6\,$\mu$s & Five control events/s. \\
\bottomrule
\end{tabularx}
\end{table}

\FloatBarrier
\section{Conclusion}
We presented task-aware tile admission for satellite image delivery, combining full-image-supervised local BNN scores with immediate pre-queue decisions and separately scheduled threshold control. In the single-bottleneck component evaluation, fixed and adaptive admission achieve 89.53\% and 91.57\% accuracy, respectively, versus 77.90\% for ordinary forwarding. Adaptive admission restores complete delivery at recovered capacity and trades some task quality relative to queue protection for lower queue pressure. The control-period sweep places its advantage over fixed admission in the tested multi-second dwell configurations; fixed admission is more accurate under the tested rapid fluctuations. Together, the two variants provide simple local mechanisms for choosing a task-quality and queue-load operating point under changing service budgets.

\authorcontributions{Conceptualization, Qin G. and Z.R.; methodology, Qin G. and Z.R.; software, Z.R.; validation, Qin G. and Z.R.; formal analysis, Z.R.; investigation, Qin G. and Z.R.; data curation, Z.R.; writing---original draft preparation, Qin G. and Z.R.; writing---review and editing, Qin G., Z.R., Y.L. and W.C.; visualization, Z.R.; supervision, W.C.}
\funding{This work was supported by the Open Fund of the National Key Laboratory of Multi-domain Data Collaborative Processing and Control (No. MDCPC-20250108).}
\dataavailability{The fire/non-fire images, image-level labels, dataset split manifests, frozen receiver and BNN checkpoints, score calibration, threshold policies, experiment configurations, receiver outputs, and analysis and plotting scripts supporting this study are retained by the authors. Requests for access to the image collection and reproducibility materials should be directed to the corresponding author at \href{mailto:zyren@xidian.edu.cn}{zyren@xidian.edu.cn}.}
\acknowledgments{Figure~\ref{fig:scenario} was generated using an AI image-generation tool.}
\conflictsofinterest{The authors declare no conflicts of interest.}

\reftitle{References}
\bibliography{references}
\end{document}